# A Nonlinear Organic Low-Frequency Sound Sensor Based on Electrochemical Coupling in a Solidified Gel Membrane

Maarten Mittmann[1],Carsten Habenicht[1,2],Andreas Hofacker[1]
Richard Kantelberg[1],Stefan Jacob[3,4],Karl Leo[1],Hans Kleemann[1]

[1] Dresden Integrated Center for Applied Physics and Photonic Materials (IAPP) and Institute for Applied Physics, TU Dresden 01062 Dresden, Germany.

[2] TUD Dresden University of Technology, University Hospital Carl Gustav Carus Dresden, Department of Anesthesiology and Intensive Care Medicine, Clinical Sensoring and Monitoring Group, 01307 Dresden, Germany.

[3] German National Metrology Institute (PTB), 38116 Braunschweig, Germany.

[4] Institute for Acoustics and Dynamics, TU Braunschweig, 38106 Braunschweig, Germany.

Measuring low-frequency or infrasound acoustic signals plays a crucial role in the monitoring of natural disasters, structural health, and predictive maintenance of critical energy structures. Smart sound sensing systems often consist of a linear sound sensor coupled to a separate processing unit, nonlinearly transforming the signal to solve the given task. However, nonlinear sensors have seen increased scientific interest in fields like reservoir computing, with the goal of minimizing power consumption by implementing the signal processing in the sensor itself. Here, the use of an organic electrochemical transistor based on conductive polymeric fibers embedded inside a free-standing solidified gel membrane as a robust, highly sensitive, and nonlinear low-frequency sound sensor is demonstrated. The slow dynamics of the device allow sensing in the low-frequency and infrasound regime with a $-3\,\mathrm{db}$ cutoff-frequency at around $1\,\mathrm{Hz}$ with power consumptions below $100\,\mu\mathrm{W}$. This work further demonstrates that the introduction of a gating mechanism increases the sensitivity, nonlinearity, and stability compared to a previously introduced linear two-terminal sensor system. As a demonstration, it is shown that a three-terminal device contains sufficient information to classify spoken digits from ten classes, using in-software reservoir computing.

## 1 Introduction

Acoustic sensing has great importance in fields like predictive maintenance [1], robotics [2], bioacoustics [3], human [4] and structural [5] health monitoring, and many more. The fundamental measuring devices for acoustic sensing are microphones, which work on the basis of having a diaphragm with one side exposed to a sound signal and the other side exposed to a reference volume. The created pressure differential causes movement of the diaphragm, which is converted to an electrical signal using a transducer. The pressure on both sides of the diaphragm should be equal when there is no excitation. Therefore, an integrated venting hole allows adjustment of the pressure inside the reference volume to ambient conditions over time. Faster pressure variations can still be measured, but signals in the low-frequency and infrasound (LF/IF) regime (typically given as below the human audible range of $20\,\mathrm{Hz}$ to $20\,\mathrm{kHz}$ [6]) are more difficult to detect since the pressure in the reference volume adapts to the slow changes, reducing the pressure gradient across the diaphragm [7]. Though difficult to measure, infrasound plays a crucial role in structural health monitoring [8, 9], predictive maintenance [10], as well as in observing and predicting natural disasters, such as avalanches [11], earthquakes [12], and volcanic eruptions [13]. Furthermore, the global IMS infrasound network exists to monitor compliance with the comprehensive nuclear-test-ban-treaty [14].

Our previous work has shown the possibility of using polymeric fibers as a two-terminal device within a free-standing liquid membrane, reacting to slow external acoustic stimulations [15]. We used electropolymerization to grow highly conductive poly-3,4-ethylenedioxythiophene hexafluorophosphate (PEDOT:$PF❑_6$) fibers inside an ion-containing sulfolane membrane, enabling seamless readout of the sensor response via changes of the electrical resistance. The growth process yielded connected (ohmic) and unconnected (capacitive) fiber branches that were electrochemically coupled through the membrane. We hypothesized that the strain on the fibers and the ionic-electronic interplay between these connected and unconnected fiber branches changed the conductivity of the fibers, causing the electronic response. However, in order to achieve this self-gating, fibers had to be thin (below $10\,\mu\mathrm{m}$) because otherwise the connected fibers were too conductive and the influence of the unconnected fibers was negligible. This resulted in a fragile system which usually could not be operated for more than a few minutes under excitation without fibers disconnecting and thus losing contact and the infrasound response. The devices reacted linearly to the acoustic stimulations.

However, the increasing demand in analyzing complex signals often goes beyond the capabilities of a purely linear sensing system. Instead, deep learning approaches combining linear sound sensors with nonlinear mathematical models have emerged [16–18], especially in the fields of geophysical monitoring of volcanic eruptions and earthquakes [19–22] and structural health monitoring [9, 23].

Further, predictive maintenance of machinery is often carried out by coupling sound sensors to deep learning approaches [24–26]. Task-specific nonlinear transformations allow to enhance the features of interest of a signal while suppressing the rest. These approaches do, however, often have the downside of needing complex data processing steps that are computationally intense [27]. Additionally, multiple sensors are typically needed to acquire the desired signal information [19, 20, 22, 23].

One alternative offering computationally less expensive signal analysis, is to directly use nonlinear sensors, as depicted schematically in Figure 1a, utilizing the dynamics of the process as echo-state properties like in physical reservoirs [28]. In general, nonlinear acoustic sensing phenomena are receiving an increasing amount of attention in recent research due to this prospect of combining sensing and computing [29–32].

In this work, we present an LF/IF sensor with a nonlinear response based on a gel membrane with an integrated polymer fiber organic electrochemical transistor (OECT) providing internal amplification for a high sensitivity of up to $100\,\mathrm{mV/Pa}$ in a frequency range from $50\,\mathrm{mHz}$ to $100\,\mathrm{Hz}$, while maintaining a power consumption below $100\,\mathrm{\mu W}$. We show that the acoustic stimulations are strong enough for excitation of the nonlinear dynamics of the polymer fiber system and that the nonlinear signal response enables efficient signal classification using the computational framework of reservoir computing.

## 2 Results and Discussion

Here, we present an improved device design based on the previous findings presented in [15] by using three-terminal devices with an added gate electrode to form an organic electrochemical transistor, as depicted in Figure 1b and 1c. This introduces an internal amplification and allows fibers to be grown thicker (typically around $100\,\mathrm{\mu m}$) as long as the gate is able to sufficiently dope and dedope the channel. A microscopic image of a real device is shown in Figure S1. A layer of PEDOT:PF$❑_6$ was grown onto the gold electrode serving as the gate to increase the capacitance and thus the capability of switching the conduction state of the fiber channel. The growth process happened in a liquid gel membrane based on sulfolane, the schematic fabrication process is depicted in Figure S2. The solution further contained components that allowed a crosslinking process to occur when UV light was shined onto the system, thus forming a solidified gel around the fibers. This work will therefore differentiate between a liquid and solidified gel membrane, depending on the crosslinking state. The membrane served as the gel electrolyte and oscillating membrane simultaneously, introducing a coupling mechanism between mechanical deflection and conduction properties. The resulting transfer curve at rest (see Figure S3) when varying the gate-source voltage ($V_{\text{gs}}$) shows typical currents in the range of $10^{-4}\,\text{A}$ to $10^{-5}\,\text{A}$ when the device is on and $10^{-6}\,\text{A}$ to $10^{-7}\,\text{A}$ when the device is off. The parameters of transistor performance are consistent with our previous work on PEDOT:PF$❑_6$ polymer fiber OECTs in aqueous environments [33]. For sound measurements, constant drain-source ($V_{\text{ds}}$) and gate-source voltages were applied to the electrodes and the resulting drain current ($I_{\text{d}}$) was measured in real time. The produced sound pressure levels (SPLs) were estimated by measuring the peak-to-peak oscillations of a sulfolane film via optical coherence tomography and using the known properties of sulfolane (see Figure S4).

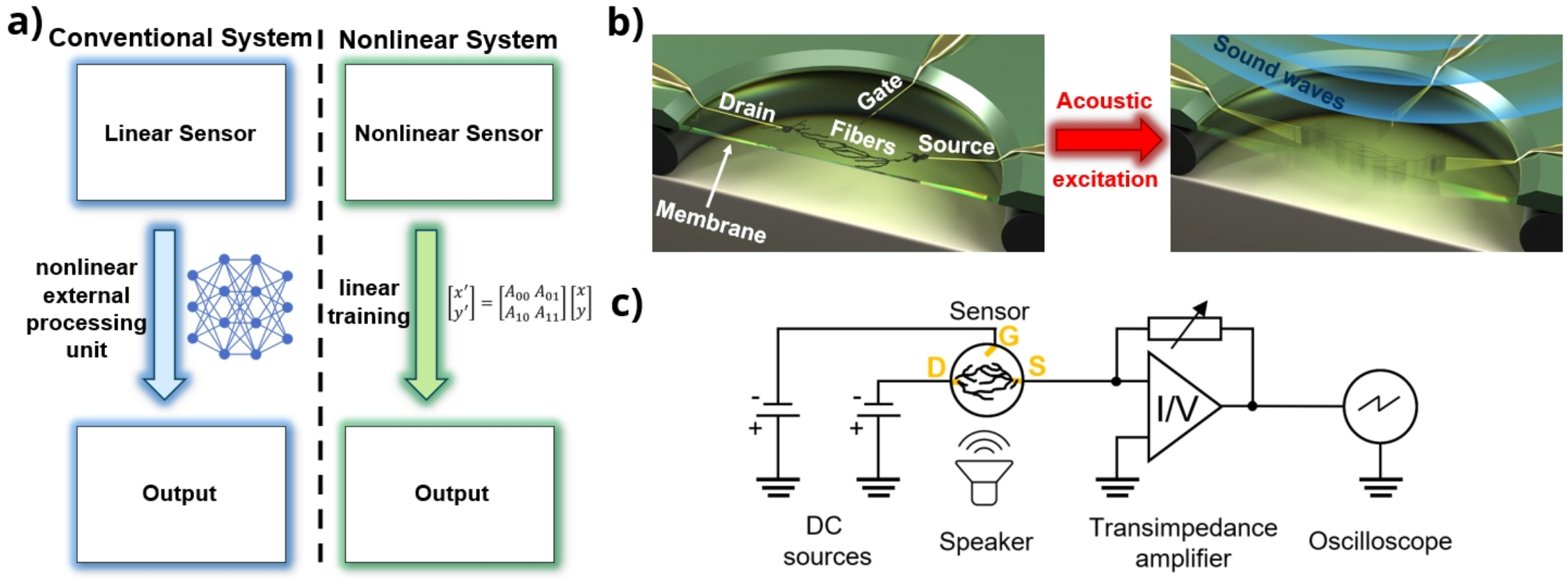

*Fig. 1: a) Working principle of a conventional sensing system and a system utilizing a nonlinear sensor. b) Schematic depiction of the OECT inside the viscoelastic film at rest and during acoustic excitation. c) Circuit diagram of the measurement setup. D, G, and S refer to the drain, gate and source electrode, respectively.*

To confirm these calculations, a measurement was performed at the German National Metrology Institute in Braunschweig (PTB) using a specialized LF/IF source including a reference microphone to verify the sensing effect and properly quantify the sensitivity of the system [34]. For this, a fiber OECT was grown inside a liquid gel solution [35] at a frequency of $200\,\text{mHz}$ and a peak-to-peak amplitude of $18\,\text{V}_{\text{pp}}$ via electropolymerization [36, 37]. To verify a connection of the fiber channel spun between source and drain electrode, the current flowing between said electrodes was monitored with a transimpedance amplifier and an oscilloscope (see Note S1). Typically, the peak-to-peak current increases by about two orders of magnitude when a connection is formed. For this measurement, the liquid gel solution was not UV treated and thus remained in its liquid state. A constant drain-source voltage of $-0.6\,V$ and a gate source-voltage of $-1.5\,V$ were applied, setting the transistor to its on-state. The device was then subjected to single-frequency time-harmonic acoustic excitations at frequencies of $1\,\mathrm{Hz}$, $10\,\mathrm{Hz}$, and $100\,\mathrm{Hz}$ with sound pressure levels between $68\,\mathrm{db}$ and $125\,\mathrm{db}$ (corresponding to $0.049\,\mathrm{Pa}$ to $35.566\,\mathrm{Pa}$). As an example, the device’s response at an excitation frequency of $10\,\mathrm{Hz}$ and an SPL of $108\,\mathrm{db}$ ($4.815\,\mathrm{Pa}$) is shown in Figure 2a for the full measurement and in Figure 2b for a $1\,\mathrm{s}$-cutout (see Note S2). During the excitation, the device showed a clear modulation of the before constant drain current. The deviation of the sensor’s time signal from the time harmonic signal is a clear sign of nonlinearity, which was not apparent in the previous work with two-terminal devices [15] and is further discussed later in this section. Additionally, the change in current is increased by two to three orders of magnitude compared to the two-terminal device reported in [15] thanks to the amplification mechanism introduced by the gate electrode. The power spectral density (PSD) was computed using Welch’s method [38] with twenty periods of the signal in each segment and the result is depicted in Figure 2c. While the strongest peak is in fact at the excitation frequency, the sensor’s response also shows many higher harmonics. In this work, the total harmonic distortion (THD) is used as a measure of nonlinearity of the device’s response signal, with higher values corresponding to higher nonlinearity [39, 40]. It is defined as

$$THD = \frac{\sqrt{I_1^2 + I_2^2 + \ldots + I_n^2}}{I_0},$$

where $I_0$ is the root mean square (RMS) current modulation of the DC signal upon acoustic stimulation at the excitation frequency (fundamental component) and $I_1$ to $I_n$ are the RMS values of the $n^{th}$ harmonic current modulation. The band-limited RMS currents are obtained by integrating each peak in the PSD over the one third octave band regarding the peak frequency and then taking the square root. For the measurement shown in Figure 2a-c, the THD has a value of $77\,\%$ ($-2.27\,\mathrm{db}c$ regarding the main mode) when considering nine higher harmonics, meaning that the power put into them was nearly as high as the power put into the fundamental component.

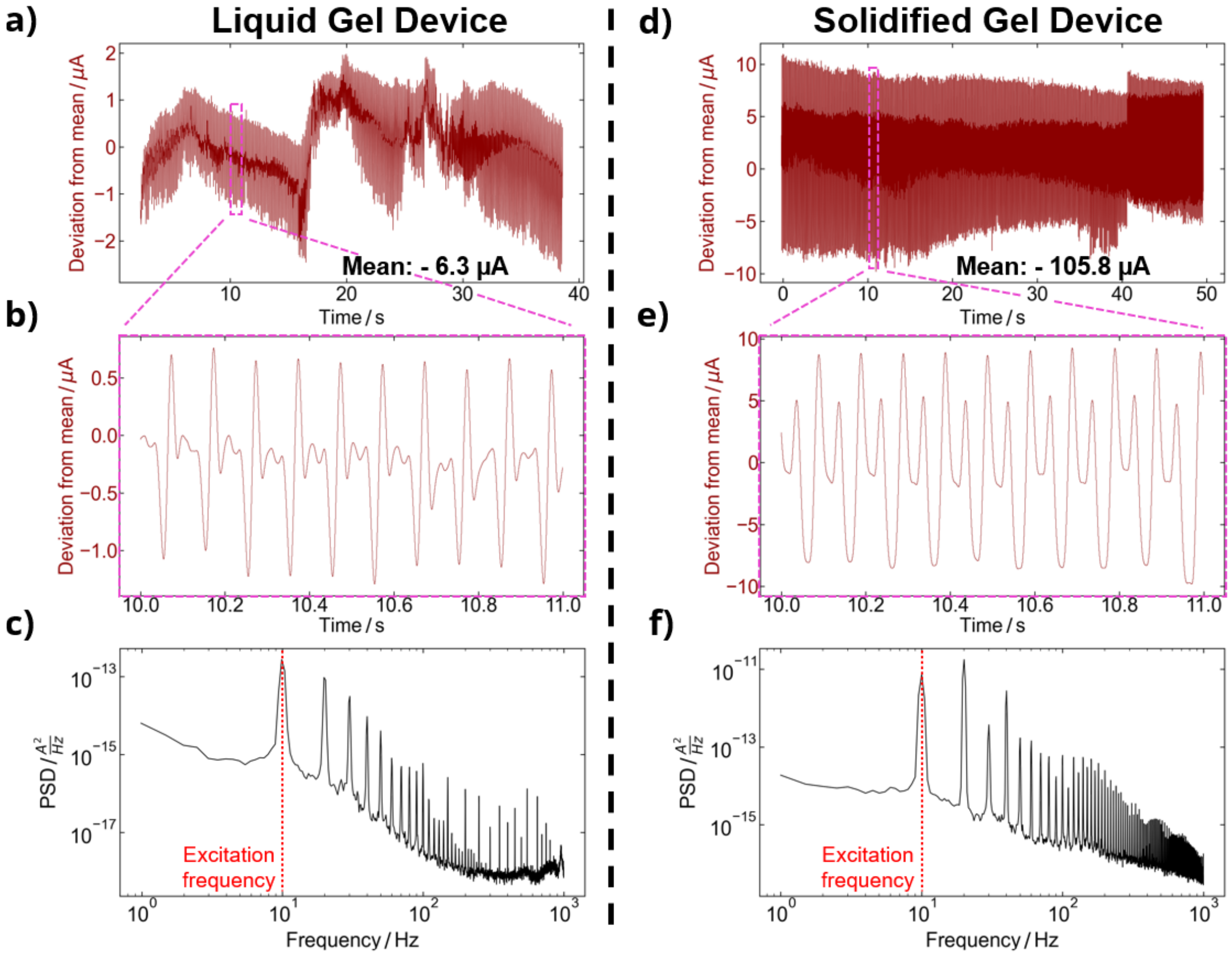

*Fig.2 a) Response of a polymeric fiber OECT in liquid gel environment operated at* $\mathrm{V_{gs}} = -1.5\,\mathrm{V}$ *and* $\mathrm{V_{ds}} = -0.6\,\mathrm{V}$ *to an excitation of* $10\,\mathrm{Hz}$ *at an SPL of* $108\,\mathrm{db}$ *(*$4.815\,\mathrm{Pa}$*). b)* $1\,\mathrm{s}$*-cutout of the liquid gel device measurement with subtracted drift. c) PSD of the liquid gel device measurement. d) Response of a polymeric fiber OECT in solidified gel environment operated at* $\mathrm{V_{gs}} = -1\,\mathrm{V}$ *and* $\mathrm{V_{ds}} = -0.3\,\mathrm{V}$ *to an excitation of* $10\,\mathrm{Hz}$ *at an SPL of approximately* $94\,\mathrm{db}$ *(*$1\,\mathrm{Pa}$*). e)* $1\,\mathrm{s}$*-cutout of the solidified gel device measurement with subtracted drift. f) PSD of the solidified gel device measurement.*

For better comparison between devices, another important characteristic is introduced: the linear sensitivity $S_{\mathrm{lin}}$, i.e. the strength of the modulation at the excitation frequency, without considering higher harmonics. Correspondingly, a nonlinear sensitivity $S_{\mathrm{nonlin}}$ can be defined which includes the main mode as well as all distinguishable higher harmonics. In this work, the sensitivity of the devices is thus obtained via division of the band-limited RMS current by the applied sound pressure and has the unit $\mathrm{\mu A/Pa}$. The pressure in Pascal was obtained from the reference microphone. Since the sensitivity of a sound sensor is typically given in $\mathrm{mV/Pa}$ but we measure a current modulation, the signal-to-noise ratio (SNR) will be used as the main property for sensor quality. It is computed within the frequency interval $\left[\frac{f_0}{2}, 2f_{\max}\right)$, where $f_0$ denotes the fundamental frequency and $f_{\max}$ is the frequency of the highest considered harmonic.

The resulting linear sensitivity for this measurement is equal to approximately $0.099\,\mu A/Pa$, the nonlinear sensitivity (again considering the main mode and nine higher harmonics) equals around $0.125\,\mu A/Pa$, and the SNR is $17.12\,\text{db}$. With the applied drain-source voltage of $-0.6\,V$ and the resulting baseline current of $-6.3\,\mu A$ the consumed power equals $3.78\,\mu W$ for the sensor itself without the transimpedance amplifier. An exemplary commercial sensing system is the MB3a by Seismowave which reaches a sensitivity of $20\,mV/Pa$ and a self-noise of $0.13\,\text{mPa}\,\text{Hz}^{-1/2}$ at $1\,\text{Hz}$ with a power consumption of $300\,mW$ [41].

The relevant results of the several measurements are summarized in Table 1, the full measurement variables are shown in Table S1 (also see Note S3). The lowest SPL yielding a measurable response was $68\,\text{db}/0.049\,\text{Pa}$ at a $10\,\text{Hz}$ excitation. The highest tested SPL was $111\,\text{db}/7.376\,\text{Pa}$ at a frequency of $100\,\text{Hz}$. Here, the sensitivity is likely underestimated due to the integrated $10\,\text{Hz}$-filter of the current-to-voltage amplifier. Though the sensitivity values might be affected, the main purpose of this measurement was to test the sensor’s ability to operate across an extended frequency range. Even with the tested frequency lying outside of the setups working range, the device still showed a clear reaction. The SNR increases with increasing SPL for all tested excitation frequencies. Overall, a clear nonlinearity of the sensor can be seen with the amount of power put into the fundamental component and the higher harmonics being within the same order of magnitude. This specific sensor broke at an amplitude of $125\,\text{db}$.

*Table 1: Analysis of the important properties of the response of a polymeric fiber OECT to LF/IF stimulation operated at* $V_{gs}=-1.5\,V$ *and* $V_{ds}=-0.6\,V$ *at different frequencies and strengths, including the calculation of a linear and nonlinear sensitivity as well as the SNR and THD for each test.*

| $f$ | $P$ | $S_{\text{lin}}$ | $S_{\text{nonlin}}$ | SNR | THD |
| --- | --- | --- | --- | --- | --- |
| $[\text{Hz})$ | $[\text{Pa})$ | $[\mu A/Pa)$ | $[\mu A/Pa)$ | $[\text{db})$ | $[\%)$ |
| 1 | 0.561 | 0.305 | 0.613 | 3.71 | 178.34 |
| 1 | 5.356 | 0.080 | 0.092 | 10.48 | 58.98 |
| 10 | 0.049 | 0.625 | 1.263 | 2.30 | 177.24 |
| 10 | 0.507 | 0.240 | 0.410 | 3.66 | 139.93 |
| 10 | 4.815 | 0.099 | 0.125 | 17.12 | 77.00 |
| 100 | 7.376 | 0.063 | 0.064 | 18.67 | 17.74 |

Though the gate electrode has increased the current oscillation compared to the two-terminal device reported in [15], drift issues and instabilities are still apparent and can clearly be seen in Figure 2a. Therefore, tests were performed with a different device grown at the same frequency and amplitude but operated at $V_{ds} = -0.3\,V$ and $V_{gs} = -1\,V$. This time, the system was UV treated after growth and thus formed a solid electrolytic matrix around the conductive fibers [35]. A sound measurement of an excitation with a $10\,Hz$ wave and an SPL of approximately $94\,db$ ($1\,Pa$) was then performed for the solidified gel sensor. It should be noted that the infrasound source was not the same as for the measurement with the liquid gel membrane but instead the solenoid and bar magnet setup described above (see Figure S1). The resulting device response is shown in full in Figure 2d and a $1\,s$ cutout is depicted in Figure 2e. It can be seen that the solidified gel device showcases a significant improvement in terms of stability of the response to that of the liquid gel device depicted in Figure 2a. Furthermore, the nonlinearity is more prominent than in the liquid gel device, with the peak height of the first harmonic at $20\,Hz$ now being bigger than the peak height at the fundamental component in the PSD (see Figure 2f).

To properly understand this phenomenon, the exact working mechanism during excitation needs to be investigated. However, at this point in time, we can only hypothesize three possible main reasons for the current modulation with a strong possibility of superposition of several effects. One reason for the modulation might be due to mechanical deformation of the fibers and gel. Piezoresistive properties of PEDOT:PSS under deformation have been demonstrated before [42, 43] and a similar effect can be expected for the PEDOT:$PF_6$ fibers used here. The second option is a response driven by ionic doping and dedoping of the channel via the external gate electrode as well as self-gating effects between connected and unconnected fibers. When a periodic acoustic excitation reaches the sensor, the pressure gradient across the membrane causes time-dependent regions of higher or lower ion concentration to form within the system. Therefore, the effective gate-source voltage as well as potential differences between individual fibers might change, with the drain current reacting accordingly due to the OECT properties. The third option is a sensor response due to changes in capacitance. Since source, drain, and gate electrode are all immersed in the membrane at different positions, the distance between the gate and channel changes slightly depending on the membrane’s position. The same applies to unconnected fibers exhibiting self-gating effects on the connected channel. The doping state of the channel and hence the drain current is periodically altered depending on the deflection state of the membrane.

Building on these options, the nonlinearity within the response signal might be attributed to both geometric and electrochemical effects. The geometry of the device causes two movements of the horizontally installed membrane per one period of the acoustic excitation signal, one upwards and one downwards. Without other forces acting on the membrane, this would mean a main response frequency twice the excitation frequency for the stretching hypothesis, since fibers are stretched during both motions. The same goes for the capacitive response, where the distance between the fiber channel and the gate electrode increases in the same way for upward and downward deflection. For the ionic interactions, the two deflections cause different local ion distributions since the charge carriers are not homogeneously distributed in the initial position. Thus, it takes one full period of the incoming acoustic signal to reach the same doping state as before, resulting in a main response frequency matching the excitation frequency. However, the real setup is subject to gravitational pull, meaning that the downward motion is boosted while the upward motion is weakened. Therefore, the stretching and capacitive effect would cause alternating peaks with different heights in the time domain response signal. This corresponds to peaks at the excitation frequency itself as well as twice the excitation frequency in the frequency domain response signal. The second form of nonlinearity might stem from the nonlinearity of the transfer characteristics of the OECT, extensively discussed by Petrauskas *et al.* [40]. While small variations in the effective gate-source voltage yield a linear response in drain current, larger ones can exhibit a substantial nonlinearity (see Figure S3). For the three-terminal devices, typical current modulations caused by acoustic excitations reach from 10 % to over 30 %, as visible in Figure 2a and 2d. This shows that the effect of the acoustic stimulus on the drain current lies outside the small-signal model and thus, a nonlinear response is to be expected for three-terminal devices. These variations are based on the ionic-electronic interactions between the conductive fiber channel and the electrolytic matrix surrounding it and are hence directly linked to the hypothesis of the changes in local ion concentration.

In order to gain insights into the strengths of the hypothesized effects, individual measurements are analyzed. It is noticeable that a two-terminal device in a liquid gel membrane exhibits only a very small nonlinearity, as shown before in [15]. Contrary, two-terminal devices in solidified gel devices show a main response frequency of twice the excitation frequency $f_{\text{exc}}$ for small pressure variations (see Figure S5c). Higher pressure variations yield the formation of a peak at the excitation frequency as well, albeit not as strong as the $2*f_{\text{exc}}$ peak (see Figure S5d). This matches the explanation above of the nonlinearity introduced by the geometry of the device in combination with the gravitational pull and thus suggests a dominant stretching effect in two-terminal solidified gel devices while the more linear ionic effect seems to dominate in two-terminal liquid gel devices. The reason for this might be the higher rigidity of the fiber structures in the solidified gel devices which would also explain the strong response despite less mechanical deformation of the membrane compared to liquid gel devices. Fibers in solidified gel are actually stretched for all deflections, while they can loosely move around in liquid gel matrices. The transition to a three-terminal device with an external gate electrode yields a clear nonlinear response in liquid gel devices, as depicted in Figure 2a-c. Further, the peaks in the PSD are two to three order of magnitude higher than for two-terminal liquid gel devices (cf. Figure S5a,b). While the solidified gel devices already showed a geometric nonlinearity in the two-terminal configuration (see Figure S5c,d), the electrochemical nonlinearity can be seen by the stark increase of the number of higher harmonics in the three-terminal device shown in Figure 2d-f. The comparison of two- and three-terminal devices clearly indicates that the external gate electrode is crucial for the amplification of the response and introduces an additional nonlinearity to the geometric effects. Therefore, based on the electrochemical interplay in OECTs, the ionic effect seems to dominate the response.

For the same solidified gel device as depicted in Figure 2, a bandwidth measurement was performed at a set oscillator voltage of $300\,\mathrm{mV}$ (see Figure 3a). The measurement points include the main mode as well as $40$ higher harmonics, approximately the full peak-to-peak strength of the signal. It is observable that the best response is apparent at the highest tested frequency of $10\,\mathrm{Hz}$. An SNR of roughly $22.98\,\mathrm{db}$ is reached for this measurement. The corresponding nonlinear sensitivity is approximately $3.813\,\mathrm{\mu A/Pa}$ while the linear sensitivity is around $1.908\,\mathrm{\mu A/Pa}$. Unfortunately, the inertia of the bar magnet used as the oscillating body prevents measuring higher frequencies. Therefore, the upper limit of the bandwidth cannot be determined with the existing setup. The $-3\,\mathrm{db}$ cutoff frequency for the lower end of the bandwidth lies at around $1\,\mathrm{Hz}$. Even though lower frequencies fall below this line, clear reactions of the device could be recorded down to $50\,\mathrm{mHz}$, as shown in Figure 3b. Again, this is not necessarily the device’s limit but instead the lowest frequency at which the magnet can be moved reliably. The weakest response at $100\,\mathrm{mHz}$ yielded an SNR of approximately $16.79\,\mathrm{db}$, a nonlinear sensitivity of around $0.466\,\mathrm{\mu A/Pa}$, and a linear sensitivity of roughly $0.179\,\mu A/Pa$. The inset in Figure 3a shows that the sound pressure reaching the membrane decreases for decreasing frequencies (also see Figure S4). Thus, the corresponding bandwidth data points might also be underestimated in their response strength. An interesting feature observable in Figure 3b is the fact that the aforementioned frequency doubling in solidified gel devices can be seen across the whole measured bandwidth.

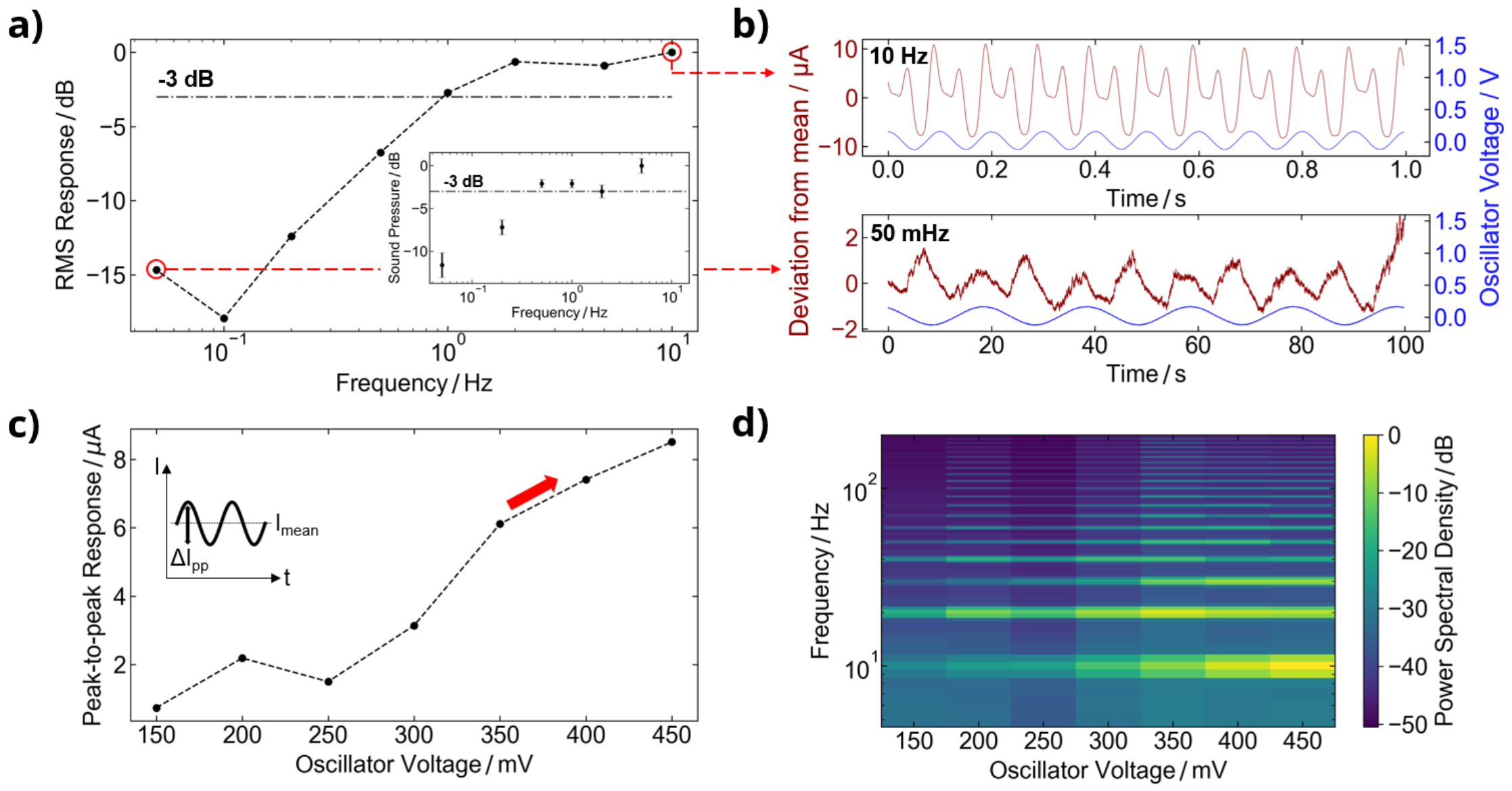

*Fig.3: a) Bandwidth measurement of a solidified gel device operated at* $-1\,V_{gs}$ *and* $-0.3\,V_{ds}$ *for tested frequencies between* $50\,mHz$ *and* $10\,Hz$. *The inset shows the differences in SPL at the membrane when the same voltage is applied to the infrasound source at different frequencies. b) Cutouts of the bandwidth measurements at* $10\,Hz$ *(top) and* $50\,mHz$ *(bottom) with subtracted drift. c) Forward sweep showing the full peak-to-peak current response of the device operated at* $-1\,V_{gs}$ *and* $-0.3\,V_{ds}$ *including* $40$ *higher harmonics of the device at different voltages applied to the infrasound source operated at* $10\,Hz$. *d) Corresponding heatmap showing the PSD values at different oscillator voltages for the forward sweep measurements at* $10\,Hz$.

The device was then operated at a fixed frequency of $10\,Hz$ with the excitation strength being varied while the full peak-to-peak response was monitored. For the sweep from low to high voltages applied to the solenoid of the infrasound source, the device followed an approximately linear trend (see Figure 3c). The PSD is shown in form of a heatmap for all seven tested excitation strengths in Figure 3d. As one would expect, the number of higher harmonics increases for stronger signals.

Another key insight is the development of the main mode’s ($10\,Hz$) strength. For low excitation strength, the device responded mainly with the first higher harmonic at $20\,Hz$ and its multiples.

Only when the signal strength was increased, the $10\,\mathrm{Hz}$ peak became stronger, ultimately surpassing the first higher harmonic in the final two measurements. This suggests that small excitations yield similar response for upward and downward bending of the membrane, thus showing the conspicuous frequency doubling while stronger excitations cause uneven responses and hence a peak forms at the fundamental frequency.

After discussing the device’s physical properties, a test of the validity of the sensor response to a real-world acoustic excitation is performed. Unfortunately, no suitable data sets matching the low frequency response of the device are available. As a surrogate, a spoken digit recognition test was performed using the free spoken digit dataset (FSDD) [44]. Because the device can only react to the envelope of the audio signal, the main focus lies on whether the obtainable information is sufficient for the classification task and not how the device compares to software-based approaches using the raw data of the audio files themselves as input since that covers a much larger bandwidth and thus contains more information. For this purpose, a single speaker (Jackson) was picked and the $50$ audio files of each of the $10$ classes (spoken digits zero to nine) were played back in a randomized order (see Methods for details) with a $1.5\,\mathrm{s}$ delay between each audio file. In the beginning, the digit zero was played five times and discarded to allow the system to adjust to the excitation. The network used for this measurement was grown at a frequency of $0.2\,\mathrm{Hz}$ and an amplitude of $18\,\mathrm{V_{pp}}$ and UV treated after connection to initialize the gelation process. The device was operated at a drain-source voltage of $-0.3\,\mathrm{V}$ and a gate-source voltage of $-1\,\mathrm{V}$. The first $50\,\mathrm{s}$ of the measured response are shown in Figure 4a. It can be seen that the system was extremely sensitive, with decreases in current of up to $30\,\%$ in regards to the baseline value without excitation of roughly $-140\,\mathrm{\mu A}$.

For digit classification, the sensor signal was cut into segments that correspond to the on- and offsets of the input audio files, and labeled with the respective digits (see Figure S6). For reservoir computing, an echo state network (ESN) classifier was used, implemented with the Python package PyRCN [45] (see Methods for ESN parameters). Each signal segment was passed through the ESN as a separate sequence, where each sample was labeled with the digit label. Inference was performed by predicting scores for each class for each sample of a given sequence and then summarizing the scores via time-weighted averaging, before choosing the class with the highest score as the final prediction.

Classification accuracy was measured using class-stratified five-fold cross-validation, yielding 400 examples in each training and 100 examples in each test set. Results are listed in Table 2. The mean accuracy was $77.2\,\%$ with a standard deviation of $3.0\,\%$, significantly higher than the guessing accuracy of $10\,\%$. Figure 4b shows the summarized confusion matrix over all test folds. Two more measurements with the same audio file sequence were performed and classified by using the same hyperparameters, but individual training for each dataset. The runs were recorded at applied gate-source voltages of $-0.4\,\mathrm{V}$ and $-0.2\,\mathrm{V}$, reaching $(68.8 \pm 4.5)\,\%$ and $(75.2 \pm 2.3)\,\%$ classification accuracy, respectively (see Figure S7 for the confusion matrices). It can be seen that most digits are classified with a similar accuracy over all runs, showcasing a good level of reproducibility even at different applied gate-source voltages.

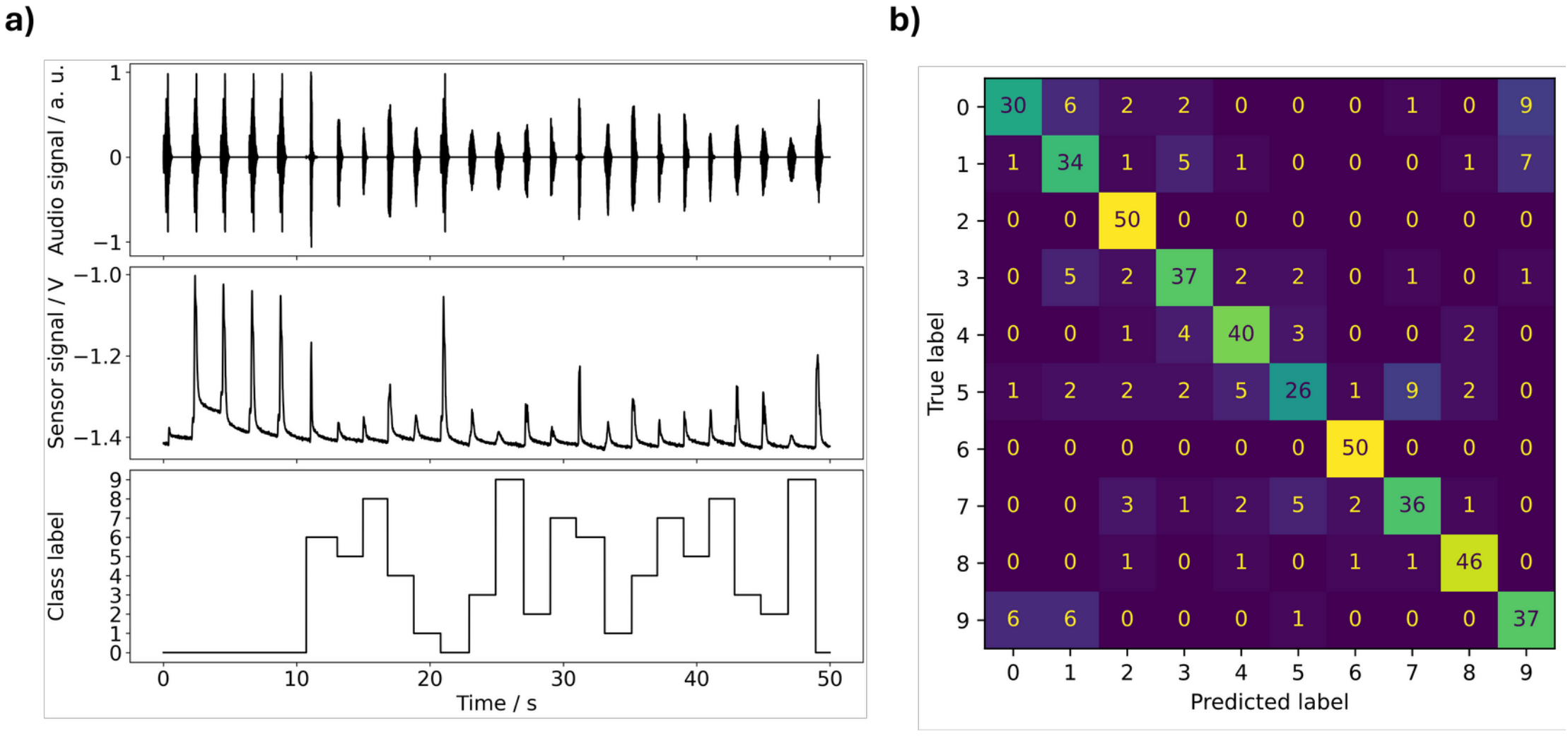

*Fig.4:a) The first $50\,s$ of the recordings for classification. A file from class "zero" is played five times in the beginning (excluded from classification) to allow the device to settle. b) Confusion matrix, summed over all test folds.*

*Table 2: Cross-validation results for classification accuracy of ten-class spoken-digit classification using an echo state network classifier.*

| Fold | Accuracy<br>[%) |
| --- | --- |
| 1 | 80 |
| 2 | 77 |
| 3 | 73 |
| 4 | 81 |
| 5 | 75 |
| **Mean** | 77.2 |
| **Stddev.** | 3.0 |

# 3 Conclusion

In this work, we show a polymeric system with an excellent sensitivity to acoustic excitations in the LF/IF regime. Furthermore, we demonstrated how the transition from a liquid to a solidified gel membrane via UV treatment can increase the stability of the response. It is clearly observable that the introduction of a gating mechanism does not only yield an amplification in response compared to a two-terminal sensor, but also adds a nonlinearity in the device’s reaction to an incoming signal. This property is of interest in areas of smart sensing systems, for example using a reservoir computing approach where a nonlinear response is needed. A resulting three-terminal sensor in a solidified gel membrane was shown to reach a classification accuracy of $77.2 \pm 3\,\%$ for $10$ classes with a single sensor output in an exemplary spoken digit recognition task, even though the frequency response of the system only captured the lowest frequencies of the input signal.

We could further improve the stability of the fibers inside the membrane, which remains the biggest challenge at this point: the micro-breaks or reinforcements during excitation prevent meaningful statements regarding the influence of parameters such as the gate-source voltage.

# 4 Methods

All chemicals mentioned in this chapter were purchased from Sigma Aldrich, if not specifically stated otherwise. Measurements were performed inside an aluminum box to reduce noise in the form of electromagnetic radiation from the environment.

**Solution for gel membrane**

To create the solution that was later used as a free-standing membrane, 4 mM of the salt tetrabutylammonium hexafluorophosphate (TBAPF6) and 200 mM of the monomer 3,4-ethylenedioxythiophene (EDOT) were added to $1\,mL$ of sulfolane. The use of sulfolane ensures a good stability of the films, due to its high boiling point at atmospheric pressure [46]. Further, $100\,mg$ of the photoinitiator 2-hydroxy-4-(2-hydroxyethoxy)-2-methylpropiophenone, $250\,mg$ of the monomer N-isopropylacrylamide (NIPAM), and $20\,\mathrm{mg}$ of the crosslinker N,N-methylenebisacrylamide were added to the solution, which was then left stirring for at least $24\,\mathrm{h}$ at $50\,^{\circ}\mathrm{C}$. The then dissolved salt lowers the melting point of the solvent, so that the solution stays liquid at room temperature afterwards.

## Substrate preparation

A $25\,\mathrm{mm} \times 25\,\mathrm{mm} \times 1.5\,\mathrm{mm}$ fiber-reinforced epoxy plate was used as the substrate for all measurements. In order to hold a gel membrane, a circular hole with a diameter of $5\,\mathrm{mm}$ was drilled into the plate and the hole was tapered to allow for a larger contact area and thus increased adhesion between the free-standing membrane and the substrate. The liquid gel was transferred by dipping one end of a glass pipe with a diameter of $5\,\mathrm{mm}$ into the desired solution and then placing that end briefly on the edge of the hole in the substrate.

Four gold wires (Goodfellow Cambridge Limited) with a thickness of $25\,\mu\mathrm{m}$ served as electrodes and had one of their ends sticking into the cutout. The gold tips stayed immersed in the solution throughout the measurements and had distances of $0.2\,\mathrm{mm}$ to $2\,\mathrm{mm}$ between each other. The other ends of the wires were fixated with a conductive silver lacquer (Hans Wolbring GmbH) and gold-coated plates at the edges of the substrate. The plates themselves were fixated on a $7.5\,\mathrm{cm}$ by $5\,\mathrm{cm}$ Teflon holder with a square cutout for the epoxy substrate using gold-plated nuts and bolts, which were then used as a contact point for electrical signals.

## Field-directed polymerization

Two of the gold wires were contacted via the gold-coated plates and screws using alligator clips, and a DC signal of $4\,\mathrm{V}$ to $6\,\mathrm{V}$ was applied with an Agilent 336000A Series Trueform Waveform Generator (Agilent Technologies) for approximately $2\,\mathrm{min}$. The potential radicalizes monomers around the anode, where they are neutralized by an anion of the salt and form longer structures following the Reynolds mechanism [47]. A layer of conductive poly-3,4-ethylenedioxythiophene hexafluorophosphate (PEDOT:PF6) grew nearly isotropically at the anode due to the potential being constant and increased the capacitance of the electrode. The cathode was removed from the setup using tweezers after this process.

The remaining two gold electrodes were then contacted and an AC square signal was applied with voltages ranging from $16\,\mathrm{V}_{\mathrm{pp}}$ to $20\,\mathrm{V}_{\mathrm{pp}}$ and a frequency between $0.1\,\mathrm{Hz}$ and $1\,\mathrm{Hz}$. The limited time of a semi-cycle governs the amount of monomer radicals accumulating close to the anode, and growth happens mainly near the electrode’s tip or its conductive polymer extension, since the electric field is strongest there. Therefore, anisotropic growth of polymer fibers toward each other was observable until a connection was formed, achieving a conductive channel [36, 37]. Treatment of the liquid gel solution with a PS UV LED 15 365nm GST15 DV UV-lamp (Pfeiffer und Seibel GmbH) for around 5 min to 10 min lead to the formation of a solidified gel membrane [35], showcasing viscoelastic properties and serving the purpose of increasing the stability of the thin free-standing membranes.

## Infrasound measurements

For the measurement at the German National Metrology Institute, the liquid gel sensor was mounted via a sealed connector to a high-precision, low-frequency secondary calibration test rig [34]. The lower side of the sensor faced the calibrator’s volume, while the upper side was exposed to the room. The test rig included a loudspeaker with a diameter of 200 mm, attached to a circular pipe measuring 247 mm in length and 289 mm in diameter. The pipe was supported by eight metal rods and sealed with air-tight lids on both ends. Sensors and cables were installed through specially designed, air-tight holders. The loudspeaker was powered by a BEAK BAA120 amplifier and driven with pure sinusoidal tones generated by a Data Translation DT9857E dynamic signal generator. This excitation pressurized the air-tight duct section, thereby applying the acoustic stimulus to the sensor. In addition to the liquid gel sensor, a primary calibrated high-precision infrasound measurement microphone (type Brüel & Kjær 4193 / GRAS 26AI) was installed to capture the reference pressure levels, which were used to determine the liquid gel sensor’s sensitivity.

All other acoustic excitations were created using a home-made infrasound generator (see Figure S1) based on a neodymium bar magnet (otom Group GmbH) with a length of 20 mm and a diameter of 5 mm, fixated with a thin latex membrane inside a copper solenoid (0.28 mm diameter copper wire with a length of 140 m from Reichelt Elektronik GmbH & Co. KG) and fed to the free-standing membrane. Application of an AC signal to the solenoid using a second waveform generator exerted time-dependent forces on the magnet, causing it to oscillate vertically and hence create pressure variations with the desired periodicity. Due to the small size, no reference microphone was included in this setup.

The current flowing through the polymeric channel inside the film during excitation was recorded by connecting a FEMTO DLPCA-200 transimpedance amplifier (Femto Messtechnik GmbH) in series with the fiber network and the Agilent 33600A Series Trueform Waveform Generator while applying a DC voltage. The amplifier has an integrated $10\,\text{Hz}$ low-pass filter which was used in most measurements to reduce noise, and its output was connected to a RIGOL MSO5074 digital oscilloscope (RIGOL Technologies CO., LTD), where the data was recorded and saved.

## Spoken digit recognition

A Logitech z333 multimedia speaker (Logitech Europe S.A.) was fixed approximately $30\,\text{cm}$ above the substrate while audio files were played. The sensor output was recorded with a sampling rate of 500 Hz using the same setup of a waveform generator for DC voltage supply, a transimpedance amplifier, and an oscilloscope as described for the infrasound measurements above. The order of the audio files is partially randomized in the following way: To prevent bias due to the device changing over time, the digit examples were arranged in blocks of ten, each block containing one example from each class. The in-block order was randomized for each block separately. All blocks were concatenated to form a contiguous audio file with all 500 digit examples. The first example of digit "zero" was then prepended five times to allow the device to adjust to the excitation.

A digital 10th-order $40\,\text{Hz}$ lowpass filter was applied to the recorded sensor output. It was implemented using the `signal.butter` function from the Python module `scipy`, version 1.13.1 [48]. The filtered signal was segmented into snippets containing a single spoken digit each (based on the on- and offsets of the input audio files after manually aligning the signal start times), labeled with its digit class ("zero" through "nine"), yielding 50 snippets for each class. For classification, a echo state network classifier using the `ESNClassifier` class from `PyRCN`, version 0.0.18 [45] was trained, with hyperparameters listed in Table 3. A custom decision strategy was implemented, for calculating a time-weighted average of sample-wise predictions before taking the `argmax` for class decision:

$$s_i = \frac{\sum_t t\, s_i(t)}{\sum_t t},$$

with class index $i$ and time index $t$. This strategy weights predictions later in time higher, where more information has had the chance to accumulate in the reservoir.

*Hyperparameters of echo state network classifier.*

| Parameter | Value |
| --- | --- |
| Hidden layer size | 400 |
| Activation | tanh |
| Input scaling | 1.0 |
| Bias scaling | 0.8 |
| Spectral radius | 1.8 |
| Leakage | 0.01 |
| Regularization coef. $\alpha$ | 0.001 |

### Optical coherence tomography

OCT images were recorded with a spectrometer-based Thorlabs Telesto optical coherance tomography system using a superluminescent diode light source (central wavelength of 1283,7 nm and a full width half maximum of 138,5 nm). The light source was focused onto the bar magnet of the infrasound source setup and picture series were recorded during oscillation of the magnet at frequencies of $0.2\,\mathrm{Hz}$, $0.5\,\mathrm{Hz}$, $1\,\mathrm{Hz}$, $2\,\mathrm{Hz}$, and $5\,\mathrm{Hz}$. Then, a sulfolane film was installed in the substrate above and all measurements were repeated with the sulfolane film as the focus point. The time between recorded frames was approximately $16.7\,\mathrm{ms}$ and the spatial resolution was $3.47\,\mathrm{\mu m}$.

## Acknowledgement

This project has received funding from the European Union’s research & innovation program FETOPEN H2020-EU.1.2.1 under GA ID: 899205 (PROGENY project).

We acknowledge the support of PTB’s Sound Measurement Technology working group during the measurement campaign.

We acknowledge the support of the Clinical Sensoring and Monitoring group (Dresden University of Technology, University Hospital Carl Gustav Carus Dresden, Department of Anesthesiology and Intensive Care Medicine) for the optical coherence tomography measurements.

Richard Kantelberg thanks the Hector Fellow Academy for their support.